\documentclass[trackchanges]{aastex701}

\usepackage{graphicx}
\graphicspath{
{fig/}{241105A/fig/}
}
\usepackage{subcaption}
\usepackage{amsmath}
\usepackage{booktabs}

\begin{document}

\title{JWST reveals a superluminous supernova associated with   merger-candidate GRB 241105A at $z=2.681$}

\author[0009-0005-4286-643X]{Yu-Han Mao}
\email{yhmao@pmo.ac.cn}
\affiliation{Purple Mountain Observatory, Chinese Academy of Sciences, Nanjing 210023, China}
\affiliation{School of Astronomy and Space Science, University of Science and Technology of China, Hefei 230026, China}

\author[0000-0002-3779-9069]{Lei Wang}
\email{leiwang@pmo.ac.cn}
\affiliation{Purple Mountain Observatory, Chinese Academy of Sciences, Nanjing 210023, China}

\author[0000-0002-0556-1857]{Hao Wang}
\email{haowang@pmo.ac.cn}
\affiliation{Purple Mountain Observatory, Chinese Academy of Sciences, Nanjing 210023, China}

\author[0000-0003-2915-7434]{Hao Zhou}
\email{haozhou@pmo.ac.cn}
\affiliation{Purple Mountain Observatory, Chinese Academy of Sciences, Nanjing 210023, China}
\affiliation{INAF/Brera Astronomical Observatory, via Bianchi 46, I-23807 Merate (LC), Italy}

\author[0000-0002-8385-7848]{Yun Wang}
\email{wangyun@pmo.ac.cn}
\affiliation{Purple Mountain Observatory, Chinese Academy of Sciences, Nanjing 210023, China}
\affiliation{Department of Astronomy, University of California, Berkeley, CA 94720-3411, USA}

\author[0000-0003-4977-9724]{Zhi-Ping Jin}
\email[show]{The corresponding author: jin@pmo.ac.cn (Z.P.J)}
\affiliation{Purple Mountain Observatory, Chinese Academy of Sciences, Nanjing 210023, China}
\affiliation{School of Astronomy and Space Science, University of Science and Technology of China, Hefei 230026, China}

\author[0000-0001-9078-5507]{Stefano Covino}
\email{stefano.covino@brera.inaf.it}
\affiliation{INAF/Brera Astronomical Observatory, via Bianchi 46, I-23807 Merate (LC), Italy}

\author[0000-0002-8966-6911]{Yi-Zhong Fan}
\email{yzfan@pmo.ac.cn}
\affiliation{Purple Mountain Observatory, Chinese Academy of Sciences, Nanjing 210023, China}
\affiliation{School of Astronomy and Space Science, University of Science and Technology of China, Hefei 230026, China}

\author[0000-0002-9758-5476]{Da-Ming Wei}
\email{dmwei@pmo.ac.cn}
\affiliation{Purple Mountain Observatory, Chinese Academy of Sciences, Nanjing 210023, China}
\affiliation{School of Astronomy and Space Science, University of Science and Technology of China, Hefei 230026, China}

\begin{abstract}
The short initial spike and extended emission of GRB~241105A resemble the prompt emission of some compact-object merger events. Yet the burst occurred close to the center of a star-forming galaxy at $z=2.681$. We report photometric evidence for an associated superluminous supernova (SN). Subtracting JWST/NIRCam images obtained 318.0~days after the burst from those obtained at 47.4~days reveals a transient in all six filters. The measured flux differences far exceed those predicted by extrapolating the early optical decay. A joint fit to the broadband light curves with a forward-shock model and the Nugent Type~Ib/c template indicates that the SN dominates the transient emission at the first JWST epoch. The inferred rest-frame peak absolute magnitude of $M_V\simeq-21.2$~mag is nearly two magnitudes brighter than the median of our GRB-SN sample. Scaling the spectra of SN~1998bw to the JWST flux differences yields a similar estimate. These observations provide compelling evidence for a GRB-associated superluminous SN at high redshift and suggest that massive-star collapse can produce bursts that resemble short GRBs with extended emission.
\end{abstract}


\section{Introduction}

Gamma-ray bursts (GRBs) are traditionally classified into short and long bursts based on their prompt-emission duration and spectral hardness, with $T_{90}\simeq2$~s commonly adopted as the dividing line \citep{1993ApJ...413L.101K}. The two populations are generally associated with different progenitor channels. Long GRBs predominantly originate from the core collapse of massive stars, as established by their associations with broad-lined Type~Ic supernovae (SNe; \citealt{1998Natur.395..670G,2003Natur.423..847H,2003ApJ...591L..17S}). Short GRBs are primarily associated with compact-object mergers, as demonstrated by the joint detection of the gravitational-wave event GW170817 and GRB~170817A \citep{2014ARA&A..52...43B,2017ApJ...848L..13A}.

However, the observational classification based on duration does not always correspond to the physical origin of a GRB. GRB~060614 exhibited a short initial spike followed by extended emission (EE), but no accompanying SN was detected despite deep optical observations \citep{2006Natur.444.1044G,2006Natur.444.1047F}. The late-time excess was subsequently interpreted as a kilonova (KN) \citep{2015NatCo...6.7323Y,2015ApJ...811L..22J}. The detection of KNe associated with the long-duration GRBs~211211A and 230307A further demonstrated that compact-object mergers can produce bursts lasting well beyond 2~s \citep{2022Natur.612..223R,2024Natur.626..737L}. Conversely, GRB~200826A, with an observed duration of approximately 1~s, was associated with an SN, demonstrating that massive-star collapse can also produce short-duration GRBs \citep{2021NatAs...5..917A,2021NatAs...5..911Z,2022ApJ...932....1R}, as speculated theoretically \citep{2005ApJ...628..867F}. These events highlight the importance of identifying an associated SN or KN in determining the progenitor of a GRB.

GRB~241105A, at a spectroscopic redshift of $z=2.681$ \citep{2024GCN.38167....1I}, exhibits a short initial spike lasting approximately 1.5~s, followed by weaker extended emission lasting about 64~s \citep{2025MNRAS.544..548D}. This temporal morphology resembles that of some merger-driven GRBs with EE \citep{2022Natur.612..223R,2015NatCo...6.7323Y}, but the active star formation, low metallicity, and small projected offset of the GRB from its host galaxy are consistent with a massive-star progenitor \citep{2025MNRAS.544..548D}. The physical origin of GRB~241105A therefore remains uncertain, and the identification of an associated SN would provide a smoking-gun signature of its massive star progenitor.

The detection of GRB-associated SNe at high redshift is challenging because their emission can be outshone by the afterglow and host galaxy. The high sensitivity and angular resolution of the James Webb Space Telescope (JWST) have enabled searches for such counterparts at much greater distances, as illustrated by GRB~250314A at $z\simeq7.3$ \citep{2025A&A...704L...8L}. GRB~241105A was observed with JWST approximately 47.4~days after the burst, corresponding to about 13~days in the rest frame, close to the expected peak of a typical GRB-associated SN \citep{2017AdAst2017E...5C}. However, the bright host galaxy prevented a conclusive identification of an SN in the first-epoch observations \citep{2024GCN.38654....1D,2025MNRAS.544..548D}.

In this work, we use two epochs of JWST/NIRCam imaging obtained 47.4 and 318.0~days after GRB~241105A to isolate the variable emission from the underlying host galaxy through image subtraction. The early optical decay provides a baseline for quantifying the late-time excess. We then jointly fit the radio, optical, near-infrared, and X-ray light curves with a forward-shock model and an SN template to constrain the afterglow contribution to the JWST flux differences and infer the peak luminosity of the SN. Throughout this work, we adopt the same flat $\Lambda$CDM cosmology as \citet{2025MNRAS.544..548D}, with $H_0=70~\mathrm{km\,s^{-1}\,Mpc^{-1}}$, $\Omega_{\rm m}=0.3$, and $\Omega_\Lambda=0.7$.

\section{Observations and Data Reduction}

\subsection{GRB Detection and Multiwavelength Follow-up}

GRB~241105A triggered the Fermi Gamma-ray Burst Monitor (GBM) on 2024 November 5 at 16:06:04.66 UTC ($T_0$; trigger bn241105671; \citealt{2024GCN.38085....1F}). The burst was also detected by Swift/BAT \citep{2024GCN.38091....1D}, Konus-Wind \citep{2024GCN.38103....1F}, and SVOM/GRM \citep{2024GCN.38123....1S}. Its duration measured by Fermi/GBM in the 50--300~keV energy band was $T_{90}=69.0\pm13.5$~s \citep{2025MNRAS.544..548D}. We analyzed publicly available imaging data from JWST, the VLT, and Gemini South, along with X-ray data from Swift and Chandra. Additional follow-up measurements were compiled from GCN Circulars and the literature \citep[e.g.,][]{2025MNRAS.544..548D}.

\subsection{JWST/NIRCam Observations and Data Reduction}
\label{sec:nircam}

Two epochs of JWST/NIRCam imaging of GRB~241105A were obtained under Director's Discretionary Time program 9228 (PI: Dimple). Both epochs used NIRCam module B with six broadband filters: F070W, F115W, F150W, F277W, F356W, and F444W \citep{2023PASP..135b8001R}. At $z=2.681$, these filters cover rest-frame wavelengths from approximately 0.19 to $1.20\,\mu$m. The two visits took place on 2024 December 23 and 2025 September 19, 47.4 and 318.0~days after the burst, respectively. These correspond to 12.9 and 86.4~days in the rest frame. The observation log is given in Table~\ref{tab:phot}. 

We reduced the uncalibrated NIRCam exposures (\texttt{uncal} files) from the Mikulski Archive for Space Telescopes (MAST) with the JWST pipeline v3.0.0 (\texttt{stcal} v1.22.0) and Calibration Reference Data System (CRDS v14.1.1) context \texttt{jwst\_1639.pmap}. In Stage~1, we enabled \texttt{clean\_flicker\_noise} with the automatic NIRCam imaging settings to suppress correlated $1/f$ noise before ramp fitting. Stage~2 assigned the world coordinate system (WCS), applied flat fields, and calibrated the surface brightness in MJy~sr$^{-1}$ using \texttt{jwst\_nircam\_photom\_0170.fits} (NRCB3) and \texttt{jwst\_nircam\_photom\_0171.fits} (NRCBLONG).

With few Gaia stars near the burst, we registered the images in three steps. First, we propagated Gaia DR4 positions to each epoch using the catalog proper motions. With \texttt{TweakReg}, we tied eight of the 12 filter--epoch combinations directly to Gaia using three to six stars per fit. We used Gaia-anchored catalogs from the same visit for the remaining four, tying F070W to F115W at both epochs and F277W and F444W to F356W at the first epoch. We ran the Stage~3 \texttt{SkyMatch} and outlier detection steps separately for each filter and epoch to preserve variability between visits.

Second, we measured the centroids of stars and compact extended sources $1.5\arcsec$--$20\arcsec$ from the burst on detection images smoothed to a common $0.2\arcsec$ resolution. Rejecting blends and inconsistent positions left 69 sources in the multiband reference catalog. We fitted shifts and rotations relative to the first F150W exposure, whose linearized WCS defined the common grid. For each filter and visit, we combined the three exposures covering the burst with the pipeline's Drizzle resampler \citep{fruchter2002drizzle}, using inverse-variance weights, a square kernel, $\mathtt{pixfrac}=1$, and $0.03087\arcsec$ pixels. We applied no deconvolution.

Third, we tested subpixel shifts between the two visits and
inspected the resulting difference images for dipole residuals
around persistent sources. As all six filters had been resampled
onto a common astrometric grid defined by the first F150W
exposure, we applied a uniform astrometric offset of
$(\Delta\alpha\cos\delta,\Delta\delta)=(-4.03,+10.15)$~mas
to the second-epoch mosaics in all six filters, corresponding to a diagonal displacement of no more than $0.354$ output pixels.

We subtracted a smooth background from each mosaic using source masks from both epochs. We modeled the local point-spread function (PSF) of each exposure with STPSF v2.3.1 \citep{2014SPIE.9143E..3XP,STPSF_matching}, using the wavefront measurement closest in time to each visit and assuming a flat $f_\nu$ spectrum. We projected each model onto the common grid using the exposure WCS and combined the models with the same masks and weights as the science data. We then convolved each mosaic with the PSF of the other visit.

To determine the relative photometric scale, we measured isolated field sources in the PSF-matched mosaics with identical Gaussian weights at both epochs. We excluded the central $3\arcsec$ around the burst and sources flagged for saturation in any exposure. For each filter, we estimated $\ln a$ from the inverse-variance weighted mean of the log flux ratios $\ln(F_1/F_2)$, iteratively rejecting outliers. The 14--35 reference sources per filter yielded scale factors $a$ of 0.991--1.008.

After matching the local backgrounds, we subtracted the scaled second-epoch mosaic from the first to remove the host emission. We measured the difference flux densities using optimal-aperture correction (OAC). In each filter, we selected the aperture radius at which the annular signal-to-noise ratio first fell to unity and corrected the enclosed flux using the matched PSF. The uncertainties include the scatter in blank apertures and the uncertainty in the relative photometric scale. As a cross-check, we repeated the subtraction with an equal mixture of empirical and simulated PSFs and fitted the resulting PSF to the difference image (mixPSF). Appendix~\ref{app:nircam} describes both methods and compares the measurements.

\subsection{Optical and Near-infrared Follow-up}

The optical afterglow was first detected by the Gravitational-wave Optical Transient Observer (GOTO) in the $L$ band 0.48~hr after the burst \citep{2025MNRAS.544..548D}. Subsequent optical observations were obtained with BOOTES-7, VLT/FORS2, and the Visible Telescope (VT) on board SVOM \citep{2024GCN.38106....1H,2024GCN.38097....1I,2024GCN.38099....1S}. We adopted the measurements compiled by \citet{2025MNRAS.544..548D}. Following their analysis, we excluded the discrepant NTT and ATLAS measurements.

To separate the transient emission from the host galaxy, we constructed difference images using archival observations from Gemini South/GMOS and VLT/FORS2. The GMOS observations cover the $r'$, $i'$, and $z'$ bands in November 2024, with the January 2025 images serving as references. FORS2 imaged the field in both $R$\_SPECIAL and $z$\_GUNN on 2024 November 7 and 29, with an additional $R$-band observation on November 8. The final FORS2 observations on 2025 November 14, approximately 373~days after the burst, provided the reference images in both bands. The FORS2 $R$- and $z$-band images were corrected for fringing as described in Appendix~\ref{app:fors2}.

After image registration, PSF matching, and photometric scaling, we measured the difference fluxes in all three GMOS bands and the FORS2 $R$ band using aperture photometry. For the FORS2 $z$ band, PSF fitting yielded substantially less scatter at blank-sky positions than aperture photometry and was therefore adopted. To avoid double counting, our difference measurements replace the previously reported Gemini and FORS2 photometry at 1.4--1.5~days.

VLT/HAWK-I extended the coverage to the near-infrared with $J$- and $K_s$-band observations at approximately 2.5 and 23.4~days after the burst. In each band, we subtracted the second-epoch image from the first after PSF matching. A joint fit to the two difference images provided a common source position for the OAC measurements. Table~\ref{tab:phot} summarizes the Gemini, VLT, and JWST observations used for image subtraction and the resulting difference photometry.

\begin{table*}[t]
    \centering
    \caption{Optical and Near-infrared Difference Photometry of GRB~241105A}
    \label{tab:phot}
    \small
    \renewcommand{\arraystretch}{1.20}
    \setlength{\tabcolsep}{3pt}
    \begin{tabular*}{\textwidth}{@{\extracolsep{\fill}}llrrrrrrc@{}}
        \toprule
        & & \multicolumn{3}{c}{Earlier image}
          & \multicolumn{3}{c}{Reference image}
          & Difference image \\
        \cmidrule(lr){3-5}\cmidrule(lr){6-8}\cmidrule(l){9-9}
        Instrument & Filter
        & MJD (UTC) & $\Delta t$ (d) & $t_{\rm exp}$ (s)
        & MJD (UTC) & $\Delta t$ (d) & $t_{\rm exp}$ (s)
        & AB magnitude \\
        \midrule
        Gemini/GMOS-S & $r'$          & 60621.06184 &  1.39 &   1080 & 60690.25579 &  70.58 &   2520 & $22.99^{+0.08}_{-0.07}$ \\
                      & $r'$          & 60622.09812 &  2.43 &   1800 & 60690.25579 &  70.58 &   2520 & $25.11^{+0.55}_{-0.36}$ \\
                      & $r'$          & 60623.15593 &  3.49 &   1800 & 60690.25579 &  70.58 &   2520 & $>25.06$ \\
                      & $i'$          & 60622.07683 &  2.41 &    960 & 60691.15378 &  71.48 &   2400 & $24.35^{+0.26}_{-0.21}$ \\
                      & $i'$          & 60623.18406 &  3.51 &   1800 & 60691.15378 &  71.48 &   2400 & $25.55^{+0.56}_{-0.37}$ \\
                      & $z'$          & 60622.06204 &  2.39 &    960 & 60691.19325 &  71.52 &   2280 & $>23.14$ \\
                      & $z'$          & 60623.21203 &  3.54 &   1800 & 60691.19325 &  71.52 &   2280 & $>23.34$ \\

        \addlinespace[4pt]

        VLT/FORS2     & $R$\_SPECIAL  & 60621.12821 &  1.46 &    540 & 60993.06950 & 373.40 &    360 & $23.06^{+0.12}_{-0.11}$ \\
                      & $R$\_SPECIAL  & 60622.28075 &  2.61 &    720 & 60993.06950 & 373.40 &    360 & $24.58^{+0.41}_{-0.30}$ \\
                      & $R$\_SPECIAL  & 60643.19757 & 23.53 &    720 & 60993.06950 & 373.40 &    360 & $>24.93$ \\
                      & $z$\_GUNN     & 60621.13702 &  1.47 &    540 & 60993.07374 & 373.40 &    180 & $22.86^{+0.43}_{-0.31}$ \\
                      & $z$\_GUNN     & 60643.20754 & 23.54 &    540 & 60993.07374 & 373.40 &    180 & $>22.91$ \\

        \addlinespace[4pt]

        VLT/HAWK-I    & $J$           & 60622.19086 &  2.52 &    900 & 60643.10948 &  23.44 &    900 & $23.75^{+0.42}_{-0.30}$ \\
                      & $K_s$         & 60622.20970 &  2.54 &   1140 & 60643.12782 &  23.46 &   1140 & $23.30^{+0.30}_{-0.24}$ \\

        \addlinespace[4pt]

        JWST/NIRCam & F070W & 60667.07044 & 47.40 & 1546.1 & 60937.64855 & 317.98 & 1546.1 & $26.93^{+0.37}_{-0.27}$ \\
            & F115W & 60667.09280 & 47.42 & 1546.1 & 60937.67104 & 318.00 & 1546.1 & $26.23^{+0.20}_{-0.17}$ \\
            & F150W & 60667.11542 & 47.44 & 1546.1 & 60937.69353 & 318.02 & 1546.1 & $25.58^{+0.12}_{-0.11}$ \\
            & F277W & 60667.07044 & 47.40 & 1546.1 & 60937.64855 & 317.98 & 1546.1 & $25.13^{+0.09}_{-0.08}$ \\
            & F356W & 60667.09280 & 47.42 & 1546.1 & 60937.67104 & 318.00 & 1546.1 & $24.82^{+0.07}_{-0.06}$ \\
            & F444W & 60667.11542 & 47.44 & 1546.1 & 60937.69353 & 318.02 & 1546.1 & $24.64^{+0.07}_{-0.07}$ \\
        \bottomrule
    \end{tabular*}

    \vspace{4pt}
    \begin{minipage}{\textwidth}
        \small
        \textit{Note.}---We report the mean of the individual exposure midpoints for each ground-based image and the midpoint recorded in the image header for each NIRCam image. $\Delta t$ is the observer-frame time since the \textit{Fermi}/GBM trigger (MJD~60619.670887~UTC), and $t_{\rm exp}$ is the total integration time per filter and epoch. The AB magnitudes refer to the difference flux densities before extinction correction. The NIRCam magnitudes are derived from the OAC measurements. Uncertainties are $1\sigma$, and limits indicate the $3\sigma$ depth of the difference images.
    \end{minipage}
\end{table*}

\subsection{X-ray Observations}
\label{sec:xray}

The early X-ray afterglow was observed with Swift/XRT and Einstein Probe/FXT. The XRT light curve was retrieved from the UK Swift Science Data Centre \citep{2007A&A...469..379E,2009MNRAS.397.1177E}. At 0.447~days after the burst, seven counts were recorded within the source aperture in the 0.3--10~keV band, with an expected background of 0.45 counts. Subsequent FXT observations at 22 and 38~hr revealed a rapid decline in the X-ray flux \citep{2024GCN.38124....1Z}.

The field was also observed with \textit{Chandra}/ACIS-S at 4.83~days after the burst (ObsID~28016), with a net exposure of 21.0~ks. We adopted a circular source aperture of radius $2^{\prime\prime}$ centered on the optical afterglow position and a concentric background annulus with inner and outer radii of $10^{\prime\prime}$ and $30^{\prime\prime}$, respectively. Only two events were recorded within the source aperture, compared with an expected background of 0.65 counts, yielding no significant detection of the afterglow. Using the Bayesian method of \citet{1991ApJ...374..344K}, we derived a 90\% upper limit of 0.77~nJy on the unabsorbed flux density at 1~keV, assuming a power-law spectrum with a photon index of $\Gamma=2.2$ (consistent with the time-averaged XRT spectrum) and Galactic absorption alone ($N_{\rm H,Gal}=1.52\times10^{20}$~cm$^{-2}$, \citealt{2013MNRAS.431..394W}).

\subsection{Radio Observations}
\label{sec:radio}

The Australia Telescope Compact Array (ATCA) observed GRB~241105A at 5.5, 9, and 18~GHz between 4.8 and 22.1~days after the burst. We adopted the flux densities and upper limits reported by \citet{2025MNRAS.544..548D}.

\section{Results}

\subsection{Multiwavelength Light Curves and Broadband Modeling}
\label{sec:lc}

The afterglow of GRB~241105A faded rapidly at both optical and X-ray wavelengths during the first few days. A power-law fit to the optical data between 0.41 and 3.54~days after the burst, including our Gemini/GMOS and VLT/FORS2 difference photometry, yields a temporal decay index of $\alpha_{\rm opt}=-2.92\pm0.07$ ($F_\nu\propto t^\alpha$). A separate fit to the XRT and FXT data gives $\alpha_{\rm X}=-2.27^{+0.29}_{-0.27}$. Details of the early afterglow analysis are given in Appendix~\ref{app:early}.

At radio wavelengths, the afterglow showed signs of brightening at 9 and 18~GHz between 15 and 22~days \citep{2025MNRAS.544..548D}. The JWST difference images reveal a transient at the GRB position in all six NIRCam filters, with detections above $5\sigma$ in the five filters from F115W to F444W and a weaker $3.5\sigma$ signal in F070W. Extrapolating the early optical decay to both JWST epochs gives a predicted difference flux density of only 0.52~nJy in F277W, compared with the measured value of $323\pm25$~nJy.

To test whether the apparent radio brightening could arise from the same outflow as the rapidly fading optical and X-ray afterglow, we modeled the broadband afterglow as synchrotron emission from the forward shock of a single jet. The first JWST observation took place 12.9~days after the burst in the rest frame, near the expected optical maximum of a typical GRB-SN \citep{2017AdAst2017E...5C}. We therefore included an SN component in the joint fit to estimate the relative contributions of the afterglow and the SN to the JWST flux differences.

\subsubsection{Forward-shock Model}
\label{sec:forward_shock}
In this work, we use the public afterglow code \texttt{jetsimpy} \citep{2024ApJS..273...17W,2025ApJ...990..110W} to model the dynamics of the blast wave and its afterglow emission. We assume a top-hat jet with a half-opening angle $\theta_c$ and isotropic equivalent energy $E_{\rm iso}$ propagating in an interstellar medium of number density $n_0$. The initial Lorentz factor is set to a sufficiently large value, as the coasting phase is not detected during the observations.

We follow the standard afterglow model in which electrons are accelerated into a power-law distribution by the forward shock and produce synchrotron emission. Assuming that a fraction $\epsilon_e$ of the post-shock internal energy is converted into electron kinetic energy, the minimum electron Lorentz factor is \citep{1998ApJ...497L..17S}
\begin{equation}
    \gamma_m=\frac{p-2}{p-1}\frac{\epsilon_e m_p}{m_e}(\Gamma-1),
\end{equation}
where $p$ is the electron power-law index and $\Gamma$ is the Lorentz factor of the post-shock fluid. Assuming that a fraction $\epsilon_B$ of the post-shock internal energy is converted into magnetic field energy, the magnetic field can be estimated as
\begin{equation}
    B=\sqrt{32\pi \epsilon_B \Gamma(\Gamma-1)n_0 m_p c^2}.
\end{equation}
Electrons with sufficiently high Lorentz factors cool on a timescale shorter than the dynamical time, resulting in a high energy cooling break. Assuming the global cooling approximation \citep{2002ApJ...568..820G}, the cooling Lorentz factor is
\begin{equation}
    \gamma_c = \frac{6\pi m_e\Gamma c}{\sigma_T B^2 t},
\end{equation}
where $t$ is the time in the lab frame.
In the slow cooling regime ($\gamma_m<\gamma_c$), the electron Lorentz factor distribution is
\begin{equation}
    n(\gamma)\propto
    \begin{cases}
        (\gamma/\gamma_c)^{-p}, & \gamma_m \le \gamma < \gamma_c, \\
        (\gamma/\gamma_c)^{-p-1}, & \gamma \ge \gamma_c.
    \end{cases}
\end{equation}
In the fast cooling regime ($\gamma_m>\gamma_c$), the distribution is
\begin{equation}
    n(\gamma)\propto
    \begin{cases}
        (\gamma/\gamma_m)^{-2}, & \gamma_c \le \gamma < \gamma_m, \\
        (\gamma/\gamma_m)^{-p-1}, & \gamma \ge \gamma_m.
    \end{cases}
\end{equation}
The normalization factor is determined by requiring $\int n(\gamma)\,d\gamma=n_e$, where $n_e=4\Gamma n_0$ is the post-shock electron number density. From the above electron distribution, one can compute the synchrotron emission spectrum.

In general, the synchrotron spectrum is analytically approximated by a multi-band broken power law. Since the radio emission is likely affected by synchrotron self-absorption (SSA; see \citealt{2025MNRAS.544..548D}), the spectrum exhibits three characteristic breaks: the SSA break $\nu_a$ and the characteristic frequencies associated with $\gamma_m$ and $\gamma_c$. In this situation, the spectral slopes in each band depend on the ordering of these breaks, making an analytic model rather cumbersome. For this reason, we directly compute the exact synchrotron emission and absorption coefficients from the electron distribution described above, and derive the specific intensity at the forward shock via radiative transfer. We describe our numerical method in Appendix~\ref{app:sync}.

\subsubsection{Joint Afterglow and Supernova Fit}
\label{sec:broadband}

\begin{figure}[htbp]
\centering
\includegraphics[width=0.6\textwidth]{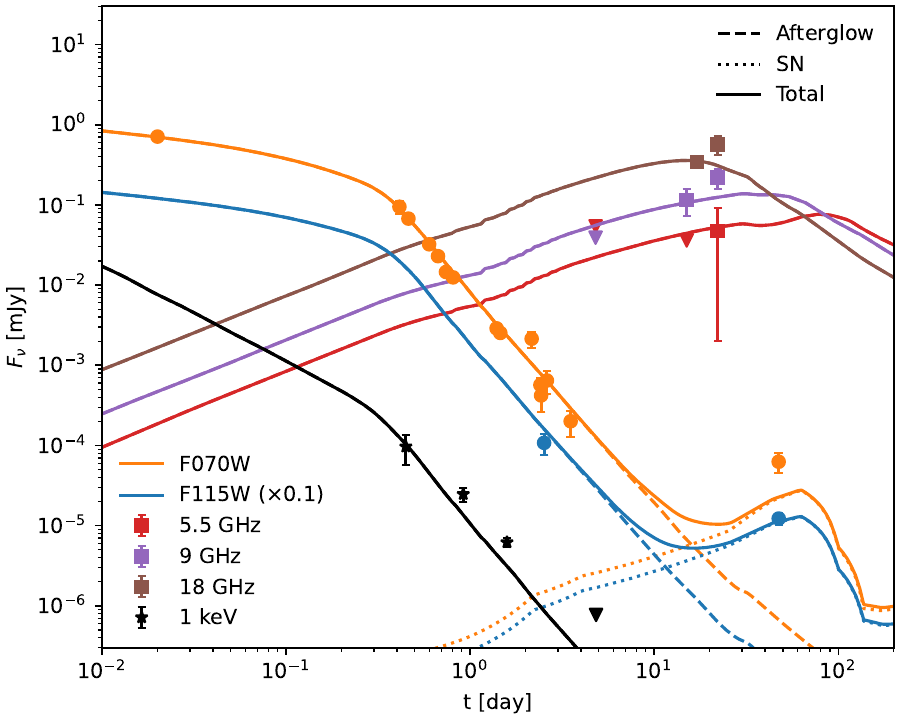}
\caption{
Multiwavelength light curves of GRB~241105A. Solid curves show the total model flux density. Dashed and dotted curves show the afterglow and SN components, respectively. Circles mark optical and near-infrared measurements, squares mark radio measurements, and stars mark X-ray flux densities at 1~keV. Downward triangles indicate upper limits. Of the six NIRCam bands, only F070W and F115W are shown. The $L$, $i'$, $R$, $r'$, and VT/$R$ measurements are grouped with F070W and the $J$ measurement with F115W. For display only, we added the modeled reference-epoch contribution to each JWST flux difference. All data and model curves in the F115W group are multiplied by 0.1. }
\label{fig:lc}
\end{figure}

The joint fit to the radio, optical, near-infrared, and X-ray light curves combines the forward-shock model described above with the Nugent Type~Ib/c hypernova template \citep{2005ApJ...624..880L}, available as \texttt{nugent-hyper} in \texttt{sncosmo}. The only free parameter of the SN template is its normalization $k_{\rm SN}$. No additional time stretch is applied beyond cosmological time dilation at $z=2.681$. The Galactic extinction was fixed at $A_{V,\rm MW}=0.03$~mag, while the host extinction was left free. The JWST reference images may still contain SN light at 86.4~rest-frame days. For each difference measurement, the model therefore accounts for both afterglow and SN emission at the two epochs. Optical and near-infrared flux densities were evaluated at a single frequency per filter. The fit assumes independent Gaussian errors and excludes upper limits. We sampled the posterior with the \texttt{nessai} nested sampler \citep{2021PhRvD.103j3006W} in \texttt{bilby} \citep{2019ApJS..241...27A}. The forward-shock model reproduces the rapid early decline in the optical and X-ray bands and predicts a gradual rise at 9~GHz between 15 and 22~days (Figure~\ref{fig:lc}).

The joint fit gives $A_{V,\rm host}=0.21\pm0.01$~mag (Table~\ref{tab:broadband}), consistent with the estimate of $0.19\pm0.09$~mag from the early optical-to-X-ray spectrum (Appendix~\ref{app:early}) and the value of $0.19\pm0.04$~mag reported by \citet{2025MNRAS.544..548D}. The fitted SN normalization is $\log_{10} k_{\rm SN}=0.76\pm0.02$, corresponding to $k_{\rm SN}\simeq5.75$. At the first JWST epoch (47.4~days), the afterglow contributes less than 5\% of the modeled transient flux density in each of the six NIRCam bands.

\begin{table}[htbp]
\centering
\caption{Parameters of the Joint Afterglow and SN Fit\label{tab:broadband}}
\smallskip
\renewcommand{\arraystretch}{1.3}
\begin{tabular}{lc}
\hline\hline
Parameter & Value (68\% credible interval) \\
\hline
$\log_{10}(n_0/\mathrm{cm}^{-3})$ & $1.41^{+0.19}_{-0.22}$ \\
$\log_{10}(E_{\rm iso}/\mathrm{erg})$ & $53.71\pm0.08$ \\
$\theta_c$ (rad) & $0.06\pm0.01$ \\
$\log_{10}\epsilon_e$ & $-0.90^{+0.08}_{-0.10}$ \\
$\log_{10}\epsilon_B$ & $-0.38^{+0.22}_{-0.20}$ \\
$p$ & $2.29\pm0.03$ \\
$A_{V,\rm host}$ (mag) & $0.21\pm0.01$ \\
$\log_{10}k_{\rm SN}$ & $0.76\pm0.02$ \\
\hline
\end{tabular}
\end{table}

\subsection{Supernova Luminosity}
\label{sec:sn}

The first JWST observation falls about four rest-frame days before $V$-band maximum in the adopted Nugent template. For $k_{\rm SN}=1$, the template has a rest-frame peak absolute magnitude of $M_{V,0}=-19.30$~mag (AB). The normalization from the joint fit (Table~\ref{tab:broadband}) implies an intrinsic peak magnitude of $M_V=M_{V,0}-2.5\log_{10}k_{\rm SN}=-21.20\pm0.05$~mag. The quoted 68\% credible interval reflects the uncertainty in $k_{\rm SN}$ for this template. The inferred peak $V$-band luminosity is about 5.3 times that of SN~1998bw ($M_V=-19.38$~mag, AB). A test fit using bandpass-integrated flux densities yielded a nearly identical peak $V$-band magnitude.

\begin{figure*}[t]
    \centering
    \includegraphics[width=\textwidth]{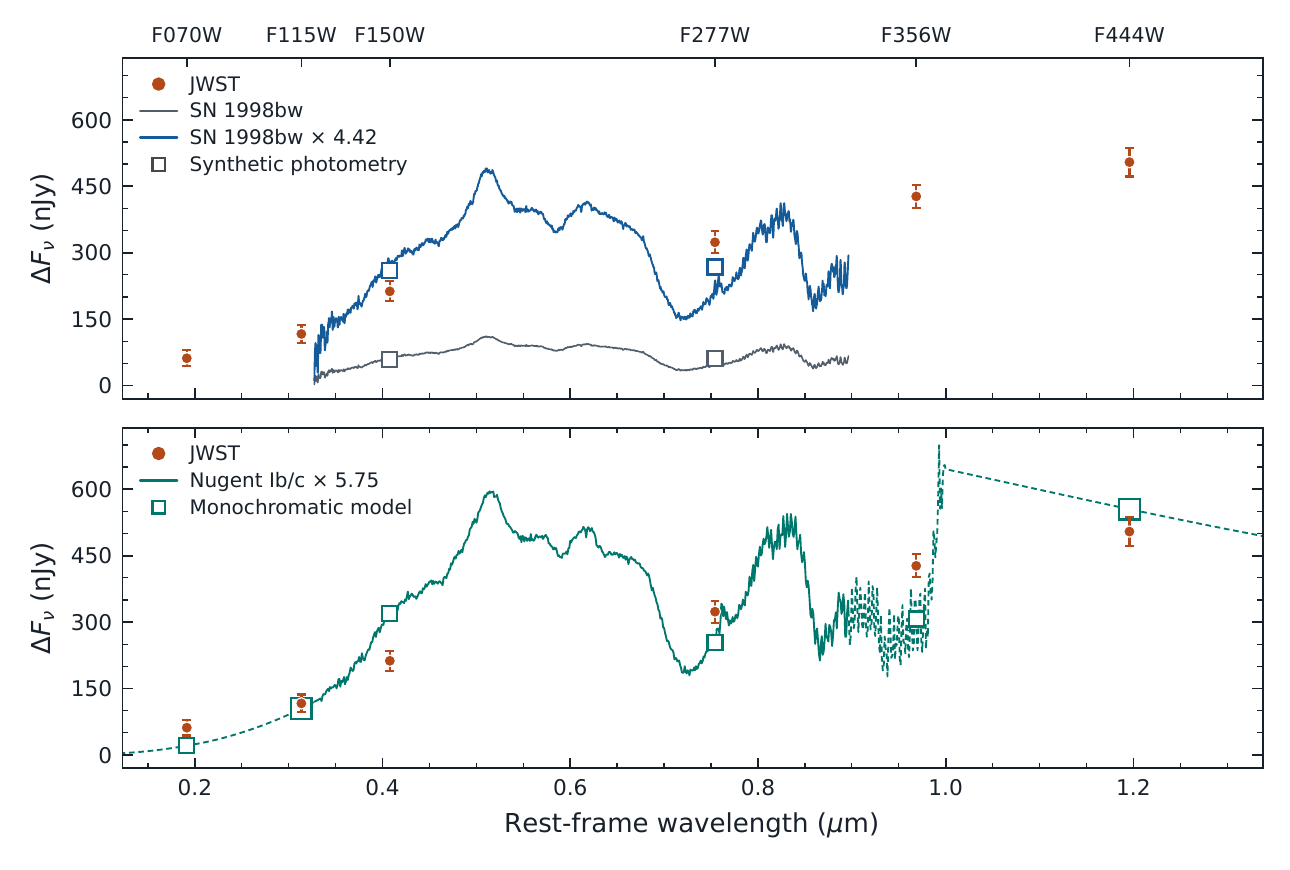}
    \caption{JWST/NIRCam difference photometry of GRB~241105A compared with SN spectra at $z=2.681$. Orange circles show the measured flux differences between 47.4 and 318.0~days, including any afterglow contribution. Error bars indicate $1\sigma$ uncertainties. The curves show SN difference spectra (day 12.9 minus day 86.4 in the rest frame) for $A_{V,\rm host}=0.21$~mag and $A_{V,\rm MW}=0.03$~mag. The model points account for the relative photometric scale of each image pair. 
    \textit{Top.} The gray and blue curves show SN~1998bw at its original luminosity and scaled by a factor of 4.42, respectively. Open squares show synthetic flux differences in F150W and F277W. 
    \textit{Bottom.} The green curve shows the Nugent Type~Ib/c template with $k_{\rm SN}\simeq5.75$ from the joint fit. Open squares show monochromatic flux differences at the NIRCam filter pivot wavelengths. Dashed segments mark wavelengths outside the common coverage of the two SN~1998bw spectra. }
    \label{fig:sn}
\end{figure*}

Figure~\ref{fig:sn} compares the JWST flux differences with predictions from the Nugent template and from SN~1998bw, associated with GRB~980425 \citep{1998Natur.395..670G}. For SN~1998bw, we calibrated the spectra of \citet{2001ApJ...555..900P} using the photometry of \citet{2011AJ....141..163C} and interpolated them to 12.9 and 86.4~days in the rest frame. At $z=2.681$, only F150W and F277W have sufficient spectral coverage at both epochs. We integrated the redshifted SN~1998bw spectra over each filter response before taking the difference between epochs.

A weighted fit to the F150W and F277W flux differences gives a scale factor of $4.42\pm0.28$ for SN~1998bw (photometric errors only). This scaling implies a peak absolute magnitude of $M_V\simeq-21.0$~mag, about 0.2~mag fainter than the value inferred from the joint fit. The two templates imply similar peak luminosities, although neither fully reproduces the relative fluxes across the filters shown in Figure~\ref{fig:sn}. Some discrepancy is expected given the diversity in color evolution among GRB-SNe \citep[e.g.,][]{2017A&A...605A.107C,2019A&A...624A.143K}.

\section{Discussion}
\label{sec:discussion}

\subsection{The Nature of the Late-time Emission}
\label{sec:late}

The extrapolation in Section~\ref{sec:lc} assumes that the early optical decay continues unbroken. To test whether the afterglow alone could explain the JWST excess, we fitted the optical, near-infrared, and X-ray data jointly with an empirical broken power law in time, assuming a single intrinsic power-law spectrum. Both temporal indices and the break time were free parameters common to all bands. The fit also determined a single, time-independent value of $A_{V,\rm host}$ and accounted for afterglow emission at both epochs of each difference measurement.

The best-fitting afterglow-only model requires the decay to flatten from $\alpha_1=-2.78$ to $\alpha_2=-0.22$ at about 3.1~days in the observer frame. The model assumes that this shallow decay persists through the second JWST epoch at 318~days, although the difference images constrain only the net change in flux between 47.4 and 318~days.

Such a pronounced and sustained flattening ($\Delta\alpha\simeq2.6$) is difficult to explain with a standard forward shock. For a spherical adiabatic blast wave in a uniform medium, the passage of the cooling break would steepen the decay by only 0.25 \citep{1998ApJ...497L..17S}. In the broadband fit (Section~\ref{sec:broadband}), an SN near optical maximum accounts for the excess while the optical afterglow continues to fade rapidly. We therefore favor an SN as the main source of the late-time emission.

\subsection{An Exceptionally Luminous GRB Supernova}
\label{sec:population}

\begin{figure*}[t]
    \centering
    \includegraphics[width=\textwidth]{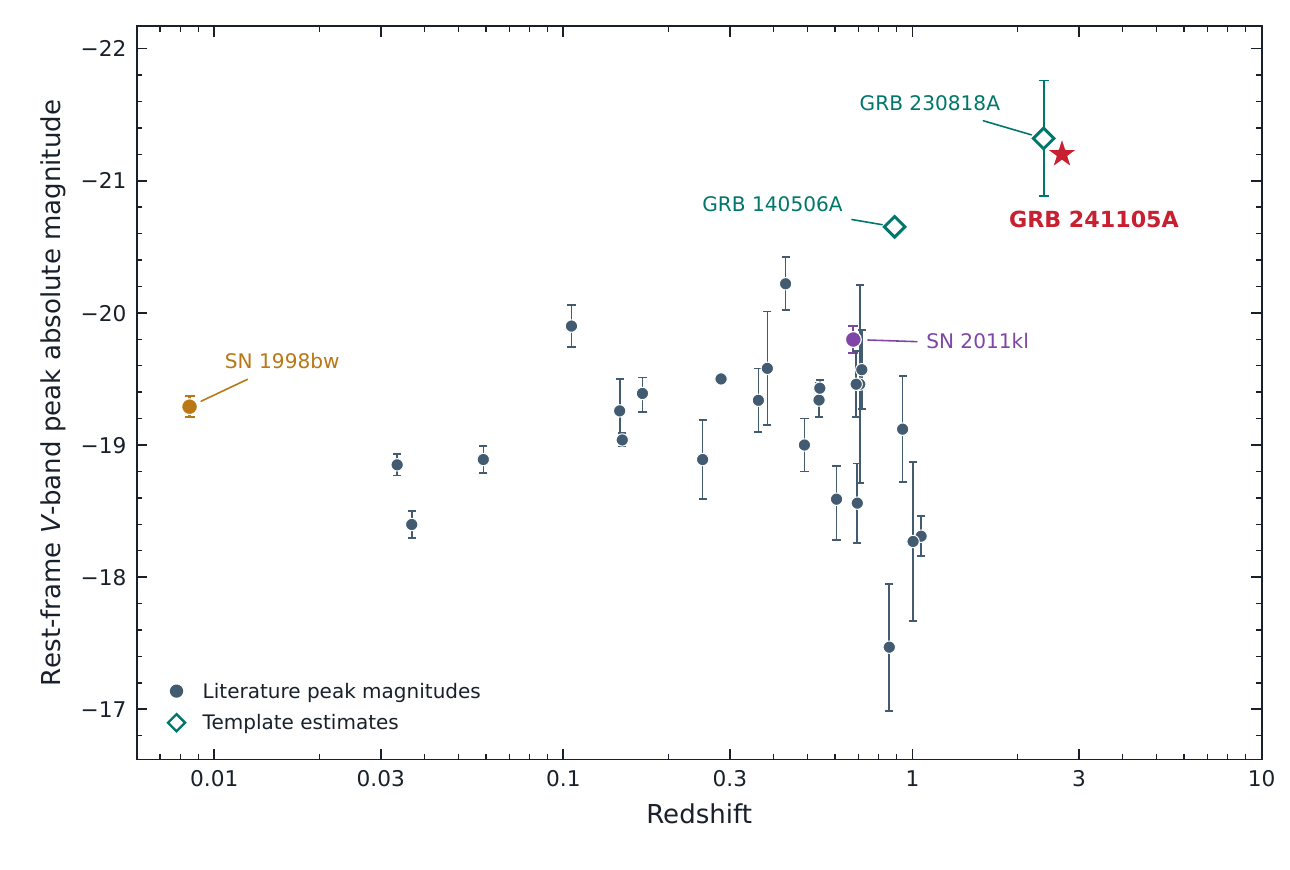}
    \caption{Rest-frame $V$-band peak absolute
    magnitudes of GRB-SNe as a function of redshift.
    Filled circles represent peak magnitudes
    reported in the literature \citep{2011MNRAS.413..669C,2014arXiv1407.3506L,2014arXiv1409.3570C,2017A&A...605A.107C,2015MNRAS.452.1535C,2017AdAst2017E...5C, 2019Natur.565..324I,2019A&A...624A.143K}, while open diamonds
    represent template-based estimates for
    GRB~140506A and GRB~230818A.
    The red star marks the peak magnitude inferred for GRB~241105A from the joint afterglow and SN fit using the Nugent template. For GRB~230818A, the estimate assumes $A_V=1.0$~mag and is based on the photometry at 53~rest-frame days, which may not coincide with maximum light.}
    \label{fig:peaks}
\end{figure*}

Figure~\ref{fig:peaks} compares the inferred peak absolute magnitude of the SN associated with GRB~241105A with those of other GRB-SNe in the rest-frame $V$ band \citep{2011MNRAS.413..669C,2014arXiv1407.3506L,2014arXiv1409.3570C,2017A&A...605A.107C,2015MNRAS.452.1535C,2017AdAst2017E...5C, 2019Natur.565..324I,2019A&A...624A.143K}. The median peak magnitude of the literature sample is approximately $-19.3$~mag. With an inferred peak magnitude of $M_V\simeq-21.2$~mag, the SN associated with GRB~241105A is nearly six times as luminous as a typical GRB-SN in the $V$ band. Its peak luminosity falls within the range observed for superluminous supernovae (SLSNe, \citealt{2019ARA&A..57..305G}).

SN~2011kl, associated with the ultra-long GRB~111209A, is a luminous GRB-SN with spectral properties distinct from those of typical GRB-SNe \citep{2015Natur.523..189G,2019A&A...624A.143K}. The SN associated with GRB~241105A is approximately 1.4~mag brighter than SN~2011kl in the $V$ band. A closer comparison in luminosity is GRB~140506A, whose luminous blue bump has been interpreted as an unusually bright SN \citep{2024A&A...684A.164K}. From the reported luminosity factors, we estimate $M_V\simeq-20.7$~mag for this event, about 0.5~mag fainter than the SN associated with GRB~241105A.

A particularly interesting comparison is GRB~230818A at $z=2.375$, which showed a late-time rebrightening between 18 and 37~rest-frame days \citep{Levan230818Av1}. By normalizing SLSN spectra \citep{2025MNRAS.541.2674A} to its F140W difference photometry at 53~rest-frame days, we estimate $M_V\simeq-21.3$~mag for a host extinction of $A_V=1.0$~mag. Adopting the lower extinction of $A_V=0.7$~mag derived from the afterglow fit of \citet{Levan230818Av1} instead gives $M_V\simeq-20.9$~mag. Both estimates are close to the peak magnitude inferred for the SN associated with GRB~241105A.

The presence of such a luminous SN favors a massive-star progenitor for GRB~241105A, consistent with its star-forming host galaxy and small projected offset \citep{2025MNRAS.544..548D}. Despite its long total duration, the short initial spike followed by extended emission resembles the prompt emission of some merger-driven GRBs. Our results suggest that this emission morphology can also accompany massive-star collapse, highlighting the importance of late-time observations in identifying GRB progenitors.

\section{Conclusions}
\label{sec:conclusions}

Subtracting the second epoch of JWST/NIRCam imaging from the first reveals a luminous transient in all six filters at the position of GRB~241105A ($z=2.681$). The measured flux differences far exceed those predicted by extrapolating the early optical decay. An empirical afterglow-only fit requires a pronounced and sustained flattening of the light curve that is difficult to explain with a standard forward shock.

In the joint fit to the broadband light curves, a single forward
shock reproduces the rapid early decline and predicts a gradual
rise at 9~GHz. At 47.4~days, the afterglow contributes less than 5\% of the modeled transient flux density in each of the six NIRCam bands. The inferred rest-frame peak magnitude of $M_V\simeq-21.2$~mag is close to the estimate of $M_V\simeq-21.0$~mag obtained by scaling the spectra of SN~1998bw. These estimates place the SN among the most luminous GRB-SNe and within the luminosity range of superluminous SNe. The likely association with an SN favors a massive-star origin for GRB~241105A despite its short initial spike and extended emission, a morphology also seen in some merger-driven GRBs.

\begin{acknowledgments}

This work was supported by the National Natural Science Foundation of China (grant Nos. 12225305, 12473049, 12321003, 12573115, 12533008, and 12603085). It was also funded by Basic Research Program of Jiangsu (No.~BK20251707). H.Z. was supported by the Postdoctoral Fellowship Program and China Postdoctoral Science Foundation under Grant Number~BX20250159 (Postdoctoral Innovation Talents Support Program). Y.W. acknowledges support from the Jiangsu Funding Program for Excellent Postdoctoral Talent (grant~2024ZB110).

This work is based in part on observations made with the NASA/ESA/CSA James Webb Space Telescope under program~9228. The data were retrieved from the Mikulski Archive for Space Telescopes (MAST) at the Space Telescope Science Institute (STScI). Both epochs of NIRCam imaging are available at \dataset[doi:10.17909/7g8q-qa43]{https://doi.org/10.17909/7g8q-qa43}. STScI is operated by the Association of Universities for Research in Astronomy, Inc. (AURA), under NASA contract \mbox{NAS5-03127} for JWST.

The FORS2 observations of GRB~241105A were collected at the European Southern Observatory under ESO programmes 114.27LW.013 and 60.A-9801(C). The reduced HAWK-I images from programme 114.27LW.017 were obtained from the ESO Science Archive Facility (\href{https://doi.org/10.18727/archive/34}{doi:10.18727/archive/34}). We also used archival FORS2 images of other fields to construct the fringe templates. These images came from ESO programmes 0104.C-0834(B), 106.21T6.016, 110.24CF.016, 113.2690.002, 114.271Q.001, and 114.27EF.001.

The Gemini South/GMOS images (program \mbox{GS-2024B-Q-108}) were retrieved from the Gemini Observatory Archive \citep{2017ASPC..512...53H}. The international Gemini Observatory is a program of NSF NOIRLab. AURA manages NOIRLab under a cooperative agreement with the U.S. National Science Foundation on behalf of the Gemini partners. We calibrated the GMOS photometry against the public catalog from Dark Energy Survey Data Release~2 \citep{2021ApJS..255...20A}.

The ACIS-S data (ObsID~28016) were obtained from the Chandra Data Archive provided by the Chandra X-ray Center. The data are available in Chandra Data Collection~770 (\dataset[doi:10.25574/cdc.770]{https://doi.org/10.25574/cdc.770}). This work made use of data supplied by the UK Swift Science Data Centre at the University of Leicester.

This work used data from ESA's \href{https://www.cosmos.esa.int/gaia}{\textit{Gaia}} mission \citep{2016A&A...595A...1G}, including Data Release~3 \citep{2023A&A...674A...1G} and Data Release~4 \citep{2026arXiv261206191G}. We used Data Release~4 for the NIRCam and HAWK-I astrometry. The \textit{Gaia} Data Processing and Analysis Consortium (\href{https://www.cosmos.esa.int/web/gaia/dpac/consortium}{DPAC}) processed these data. DPAC is funded by national institutions, particularly those participating in the Gaia Multilateral Agreement.

The SVO Filter Profile Service ``Carlos Rodrigo'' \citep{2024A&A...689A..93R} provided the HAWK-I filter transmission curves. The service is funded by MCIN/AEI/10.13039/501100011033 through grant PID2023-146210NB-I00. We thank Peter Nugent for making the supernova spectral templates publicly available.

\end{acknowledgments}

\software{
    JWST Calibration Pipeline (v3.0.0),
    STPSF (v2.3.1),
    CIAO (v4.18.0),
    DRAGONS (v4.2.2),
    ESO FORS Pipeline (v5.8.7),
    EsoRex (v3.13.11),
    HOTPANTS,
    Astropy,
    Drizzle (v3.1.0),
    Photutils (v3.1.1),
    jetsimpy,
    sncosmo,
    bilby,
    nessai,
    NumPy,
    SciPy,
    pandas,
    Matplotlib
}

\bibliographystyle{aasjournalv7} 
\bibliography{ref}               

\appendix
\section{JWST/NIRCam Difference Photometry}
\label{app:nircam}

We measured the difference flux density $\Delta F_\nu=F_{\nu,1}-aF_{\nu,2}$ with two methods, using the relative scale $a$ from Section~\ref{sec:nircam}. After subtracting the smooth sky model, we fitted a plane to each mosaic in a $400\times400$ pixel region centered on the GRB, masking detected sources and a circle of radius $3\arcsec$ around the GRB. We denote the resulting images by $J_1$ and $J_2$ and the residual registration shift of epoch~2 by $\mathcal{T}$ ($+0.25$ pixel along each axis, applied once by cubic interpolation).

\subsection{Optimal-Aperture Correction (OAC)}
\label{app:OAC}

OAC extends the standard PSF-based aperture correction by selecting the aperture radius from the radial signal-to-noise profile in each filter. Here, ``optimal'' refers to the annular signal-to-noise criterion defined below. We integrate the signal directly where it is well constrained and use the matched PSF to estimate the remaining flux. The aperture thus retains the measured signal in the core without adding the pixel noise that would enter a direct sum over the faint wings.

Let $S_j$ be the STPSF model for epoch $j$ and $K_j$ its convolution kernel on the output grid. We formed
\begin{equation}
\label{eq:oac-diff}
D_{\rm S}=J_1\ast K_2-a\,\mathcal{T}(J_2\ast K_1)-B_{\rm S},
\end{equation}
where $\ast$ denotes convolution and $B_{\rm S}$ is a residual background plane. In each filter, we fitted a two-dimensional Gaussian plus a plane to the $17\times17$ pixels around the peak in $D_{\rm S}$. Both methods used this centroid in that filter.

We estimated the local sky from a plane fitted to unmasked pixels in an annulus spanning $1.65\arcsec$--$2.25\arcsec$. Starting at $r=0.5$ pixel, we evaluated the sky-subtracted flux in one-pixel-wide annuli at intervals of 0.5 pixel. We located the first interval in which the annular signal-to-noise ratio dropped from above unity to unity or below and solved
\begin{equation}
\frac{\Delta F_{\nu,\mathrm{ann}}(R)}{\sigma_{\mathrm{ann}}(R)}=1
\end{equation}
numerically for the aperture radius $R$ in this interval. Here $\sigma_{\mathrm{ann}}$ includes both the statistical and relative calibration terms (Appendix~\ref{app:nircam-errors}).

We shifted the matched PSF $P_{\rm S}\propto S_1\ast K_2$ to the source's subpixel position and normalized it to unit sum over the full model. With fractional pixel areas $w_i(R)$ and the aperture flux density $I$ corrected for sky and blank-aperture bias, we obtained
\begin{equation}
f_R=\sum_i w_i(R)P_{{\rm S},i},\qquad
\Delta F_{\nu,{\rm OAC}}=I+I\frac{1-f_R}{f_R}=\frac{I}{f_R}.
\end{equation}
We applied identical area weights to the data and model and made no separate correction for PSF light in the sky annulus. In F070W, $f_R=0.5405$, so the aperture contains $33.26$~nJy of the estimated $61.53$~nJy. The PSF correction accounts for the remaining $28.27$~nJy.

\begin{figure*}[!ht]
    \centering
    \includegraphics[width=\textwidth]{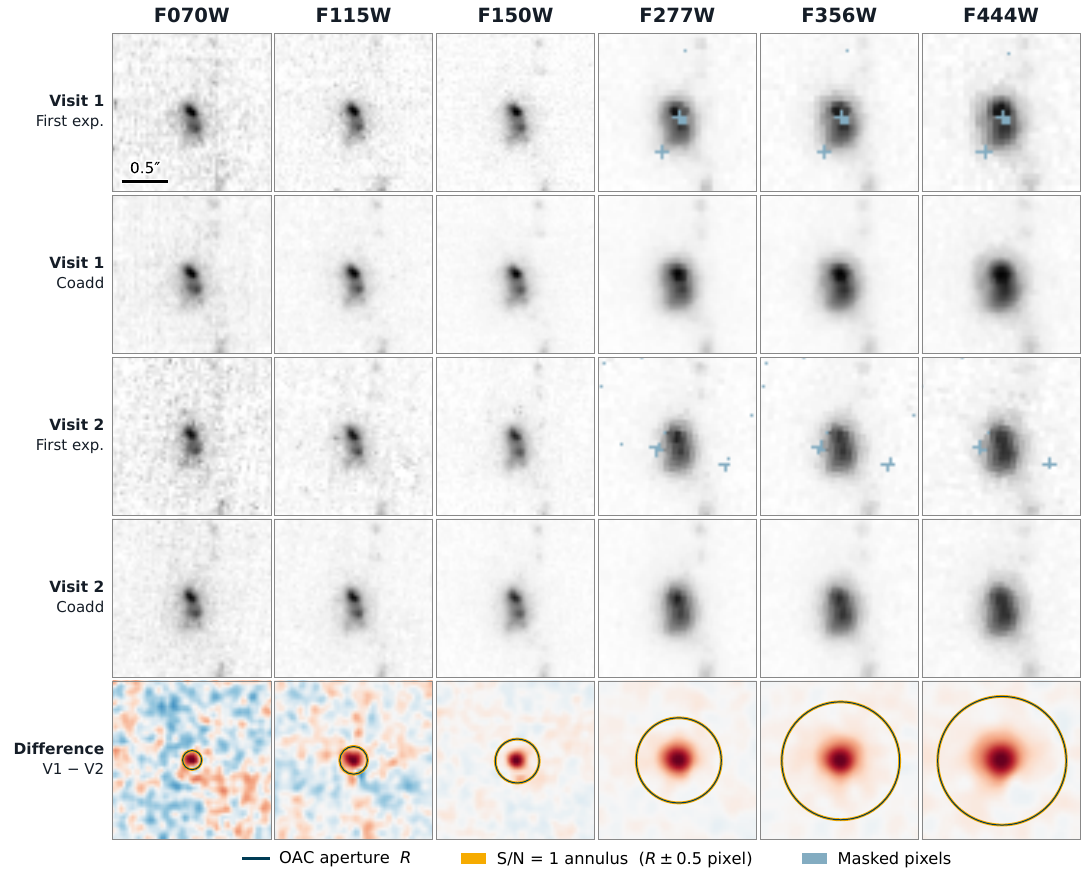}
    \caption{JWST/NIRCam images of GRB~241105A. Each column shows the same $1.70\arcsec\times1.70\arcsec$ field in one filter. Rows 1 and 2 show the first resampled exposure and the three-exposure Drizzle mosaic from visit~1. Rows 3 and 4 show the corresponding images from visit~2. Within each filter, the first four rows share the same grayscale stretch after subtraction of a constant sky level for display. Light blue marks masked pixels. The bottom row shows the PSF-matched difference between the two mosaics (visit~1 minus scaled visit~2), $D_{\rm S}$ from Equation~(\ref{eq:oac-diff}). Red and blue indicate positive and negative residuals, respectively. The color scale is symmetric about zero and set separately for each filter. The dark circle marks the aperture of radius $R$ centered on the fitted transient position. The gold band spans $R-0.5$ to $R+0.5$ pixels, where the annular signal-to-noise ratio first falls to unity. The scale bar applies to all panels.}
    \label{fig:oac-stamps}
\end{figure*}

Figure~\ref{fig:oac-stamps} shows how the source appears in individual exposures, in the coadds, and after subtraction. In each filter, the OAC radius lies midway between the inner and outer edges of the annulus in which the integrated signal equals its uncertainty.

\clearpage

To isolate sensitivity to centering, we displaced the adopted position in eight equally spaced directions at each of three offsets and repeated both measurements. We held $R$, the OAC sky plane, and the blank-sky offsets fixed, rephased both PSFs, and refitted the mixPSF amplitude and local plane. At fixed $R$, OAC was more robust to centroid offsets than mixPSF in all six filters (Table~\ref{tab:centering}). For a displacement of 0.5 pixel, the median rms fractional change across filters was $0.28\%$ for OAC and $4.10\%$ for mixPSF.

\begin{table*}[!ht]
\centering
\small
\caption{Sensitivity of the Difference Flux Density to Centroid Offsets in Native F150W Pixels}
\label{tab:centering}
\begin{tabular*}{\textwidth}{@{\extracolsep{\fill}}lrrrrrr@{}}
\toprule
 & \multicolumn{3}{c}{OAC (\%)} & \multicolumn{3}{c}{mixPSF (\%)}\\
\cmidrule(lr){2-4}\cmidrule(lr){5-7}
Filter / offset (F150W native pixels) & 0.25 & 0.50 & 1.00 & 0.25 & 0.50 & 1.00\\
\midrule
F070W & 0.35 & 0.80 & 2.18 & 2.12 & 5.61 & 17.68 \\
F115W & 0.31 & 0.68 & 1.64 & 2.15 & 6.78 & 21.90 \\
F150W & 0.20 & 0.41 & 0.92 & 1.48 & 5.44 & 18.87 \\
F277W & 0.02 & 0.05 & 0.12 & 1.20 & 2.76 & 7.55 \\
F356W & 0.06 & 0.13 & 0.25 & 1.05 & 2.36 & 6.36 \\
F444W & 0.07 & 0.14 & 0.27 & 0.70 & 1.57 & 4.27 \\
\bottomrule
\end{tabular*}
\par\smallskip
\begin{minipage}{\textwidth}
\small
\textit{Note.}---Entries are $100\,\big[\langle(F_{\delta}/F_0-1)^2\rangle\big]^{1/2}$, with equal weights for eight sky azimuths from west toward north, separated by $45^\circ$. Each method uses its own adopted difference-image peak for $F_0$. Offsets are radial distances in units of the original native F150W reference pixel ($30.87098$ mas); the three steps are $7.71775$, $15.43549$, and $30.87098$ mas, respectively. The same sky displacement is mapped through the local WCS to each filter's $1.5\times$ output grid. Registration, difference images and blank-sky corrections are fixed. OAC holds the adopted aperture radius and sky plane fixed and recomputes the phased encircled-energy correction. mixPSF refits the phased PSF amplitude and local plane within $0.75$ arcsec at each offset.
\end{minipage}
\end{table*}

\subsection{PSF Fitting with a Mixed PSF (mixPSF)}
\label{app:mixpsf}

At short wavelengths, the NIRCam detectors undersample the PSF core. In their HybPSF study, \citet{nie2024hybpsf} found that simulated NIRCam PSFs could be sharper than observed stellar profiles. In our F070W data, the peaks of the normalized STPSF models exceeded those of the empirical profiles by $27\%$ and $37\%$ in the two visits, respectively. In the stellar images, noise limits the fidelity of the faint outer diffraction spikes. We combined the two profiles to reduce sensitivity to both effects.

In each filter and visit, we used the same nearby star in the original mosaic to construct an effective PSF (ePSF), $E_j$, with \texttt{EPSFBuilder} in \texttt{Photutils} v3.1.1 at the mosaic pixel scale. We retained finite core pixels even when flagged for saturation. We centered $E_j$ and $S_j$ using Gaussian fits to their central $17\times17$ pixels, normalized each to unit sum within a $65\times65$ pixel stamp, and averaged the two stamps pixel by pixel,
\begin{equation}
M_j=\tfrac12\left(S_j^{(65)}+E_j^{(65)}\right).
\end{equation}
We shifted the second-epoch image before cross-convolution and formed a separate difference image and a common fitting template,
\begin{equation}
D_{\rm M}=J_1\ast M_2-a\,\mathcal{T}(J_2)\ast M_1-B_{\rm M},
\qquad C_{\rm M}=M_1\ast M_2 .
\end{equation}
Here $B_{\rm M}$ is a residual plane, and $C_{\rm M}$ has unit sum over its $129\times129$ pixels. Within $0.75\arcsec$ of the fixed centroid, we fitted
\begin{equation}
D_{{\rm M},i}=A\,C_{{\rm M},i}+b_0+b_x x_i+b_y y_i+\epsilon_i
\end{equation}
by inverse-variance weighted least squares, allowing either sign for the amplitude $A$.

\begin{table*}[!ht]
    \centering
    \small
    \caption{JWST/NIRCam Difference Photometry of GRB~241105A}
    \label{tab:nircam-methods}
    \begin{tabular*}{\textwidth}{@{\extracolsep{\fill}}lcccccc@{}}
        \toprule
        Filter & $a$ & $R$ & $R$ & $f_R$ & OAC & mixPSF \\
               &     & (pixels) & (arcsec) & & (nJy) & (nJy) \\
        \midrule
        F070W & $1.0041\pm0.0137$ & 3.7153 & 0.115 & 0.5405 & $61.53\pm17.72$ & $54.49\pm16.61$ \\
        F115W & $0.9909\pm0.0069$ & 5.3313 & 0.165 & 0.6612 & $116.43\pm20.02$ & $110.79\pm11.83$ \\
        F150W & $0.9938\pm0.0051$ & 7.7567 & 0.239 & 0.7340 & $212.62\pm22.51$ & $203.23\pm10.00$ \\
        F277W & $1.0078\pm0.0067$ & 14.6805 & 0.453 & 0.7952 & $323.49\pm24.95$ & $315.56\pm14.34$ \\
        F356W & $1.0063\pm0.0068$ & 19.8195 & 0.612 & 0.8157 & $427.10\pm26.17$ & $409.88\pm15.50$ \\
        F444W & $1.0042\pm0.0074$ & 20.7910 & 0.642 & 0.8032 & $504.45\pm32.41$ & $507.53\pm17.78$ \\
        \bottomrule
    \end{tabular*}
    \par\smallskip
    \begin{minipage}{\textwidth}
        \small
        \textit{Note.}---Flux densities are for the first epoch minus the scaled second epoch, before correction for extinction.
        The uncertainties are $1\sigma$. The aperture radius $R$ and enclosed energy fraction $f_R$ refer to OAC.
        The two methods use the same images, so their errors are correlated. All aperture radii in pixels are expressed in short-wavelength pixel units ($0.03087^{\prime\prime}$ per pixel).
    \end{minipage}
\end{table*}

\subsection{Photometric Uncertainties}
\label{app:nircam-errors}

We repeated each measurement on blank sky to account for noise correlations from resampling and convolution. For OAC, we treated annular and enclosed fluxes separately at each trial radius. We divided each blank measurement $f_k$ by its formal independent-pixel error $s_k$. After $3\sigma$ clipping, we computed the median $m$ of the $N$ remaining ratios $z_k=f_k/s_k$ and their robust scatter $q=1.4826\,\mathrm{median}(|z_k-m|)$. For the corresponding target measurement $f_0$ and error $s_0$, we used
\begin{equation}
F=c(f_0-ms_0),\qquad
\sigma_{\rm stat}=cqs_0\sqrt{1+1.2533^2/N}.
\end{equation}
Here $c=10^{15}\Omega_{\rm pix}$ converts the summed intensities from MJy~sr$^{-1}$ to nJy, with $\Omega_{\rm pix}=2.2400\times10^{-14}$~sr. The term proportional to $1/N$ accounts for uncertainty in the median offset. We propagated the uncertainty in $a$ through the same operator and added its contribution in quadrature. For mixPSF, $f_0=A$. For OAC, $F=I$ and $\sigma_{\rm OAC}=\sigma_I/f_R$.

As a check on the relative calibration, we withheld two to five sources per filter from the scale fit. The median ratio $F_1/(aF_2)$ for the two withheld F070W sources was $0.85\pm0.09$, compared with $0.99$--$1.01$ in the other filters.

The uncertainties in Table~\ref{tab:nircam-methods} assume fixed centroids and PSFs and, for OAC, a fixed $R$. They exclude residual host contamination, PSF mismatch, and possible nonlinearity or saturation of the reference star. To assess radius selection separately, we perturbed the observed annular and enclosed profiles together using blank-sky profiles and reselected $R$. In F070W, 199 of 200 trials yielded a valid crossing. Among these trials, the 16th and 84th percentiles of $R$ were $0.0847\arcsec$ and $0.1700\arcsec$, respectively (2.74 and 5.51 in the short-wavelength reference pixel units of Table~\ref{tab:nircam-methods}).

Despite their different treatments of the PSF, the two methods give nearly identical F115W-to-F150W flux density ratios, 0.548 for OAC and 0.545 for mixPSF. F070W is the only filter with a signal-to-noise ratio below 5 for either method (3.47 and 3.28, respectively).

\subsection{Host-galaxy Modeling}
\label{app:host-model}

\begin{figure*}[t]
    \centering
    \includegraphics[width=0.92\textwidth]{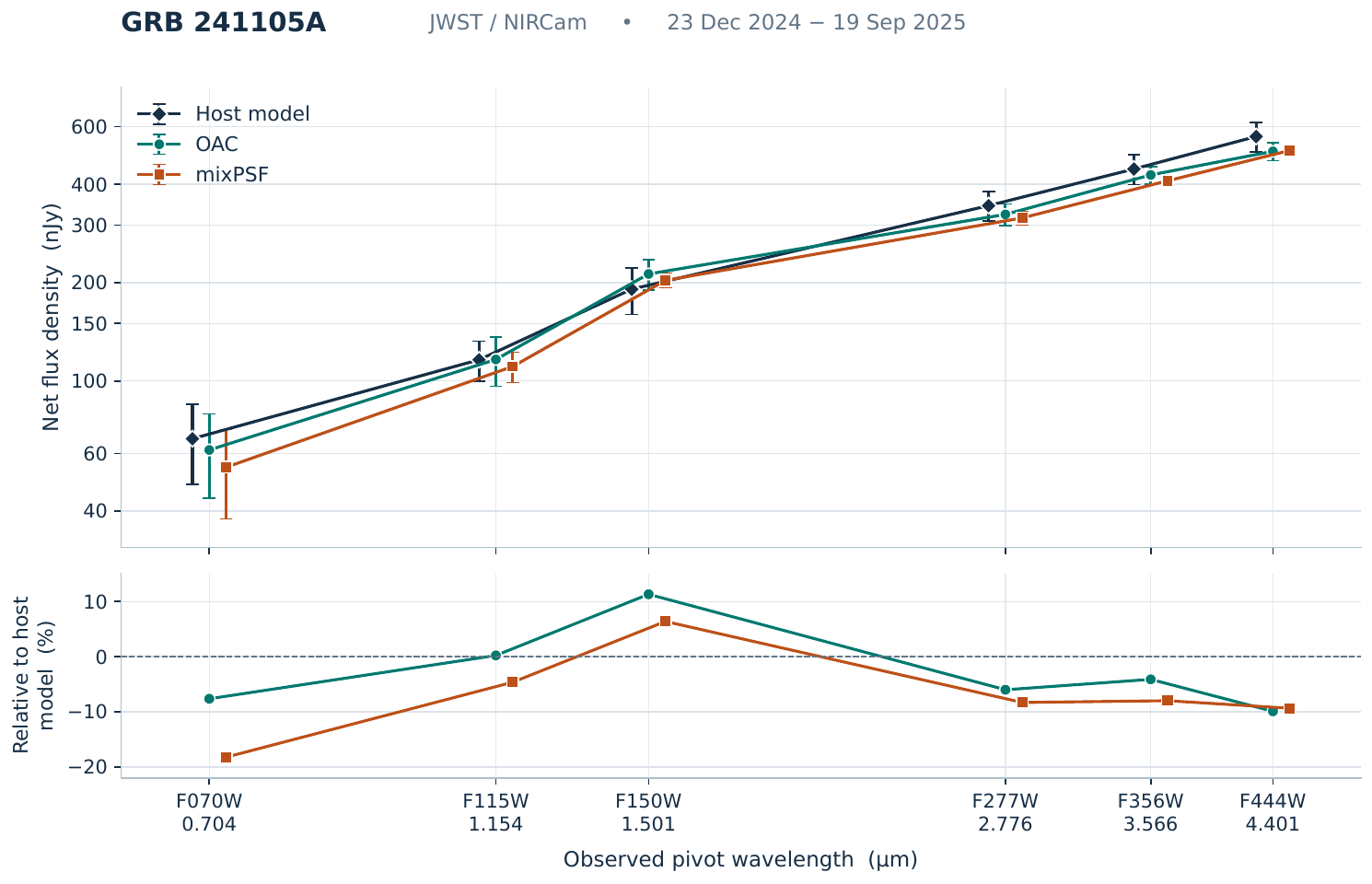}
    \caption{Change in flux density of GRB~241105A between 2024 December 23 and 2025 September 19. The upper panel compares the Visit~1 minus Visit~2 flux densities from host-galaxy modeling with those measured on the difference images using OAC and mixPSF. The lower panel shows the percentage difference of each image-subtraction measurement relative to the host-model estimate.}
    \label{fig:grb-host-sed}
\end{figure*}

As a check on the difference photometry, we modeled the host galaxy in the individual JWST/NIRCam exposures from Visit~2 (2025 September 19). Two elliptical S\'ersic components reproduced the main features of the host, and adding a compact component substantially reduced the central residuals. We tested the host morphology against six pre-burst \textit{Euclid}/VIS exposures of field~3103 obtained on 2024 August 10 at four dither positions. The VIS data favored two extended components over a single S\'ersic profile but did not independently establish the need for a compact component. Using the same host model for both visits, we fitted a point source at the GRB position separately at each epoch. The resulting changes in flux density agree broadly with the image-subtraction measurements across all six filters (Figure~\ref{fig:grb-host-sed}). A detailed analysis will be presented by Wang et al.\ (in preparation).

\section{Fringe Correction of the VLT/FORS2 Images}
\label{app:fors2}

\begin{figure*}[ht!]
    \centering
    \includegraphics[width=\textwidth]{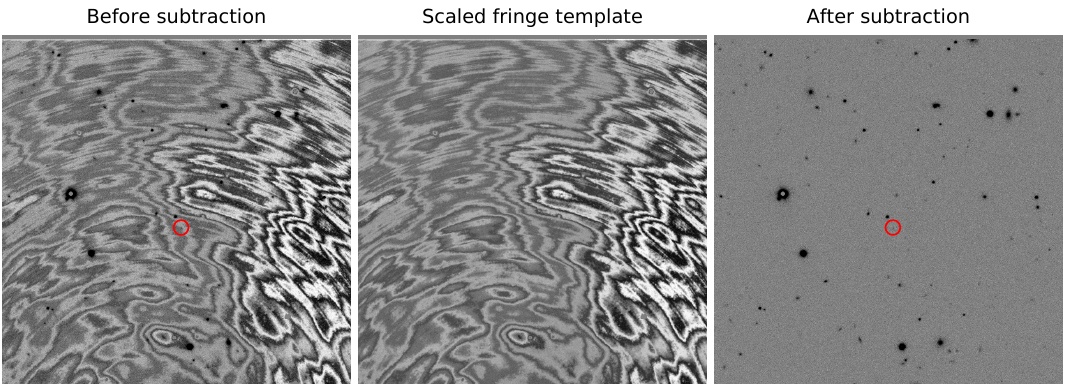}
    \caption{Fringe subtraction in a VLT/FORS2 $z$-band exposure
    obtained on 2024 November 7. The left and right panels show
    the image before and after fringe subtraction, respectively.
    The middle panel shows the scaled fringe template derived
    from six dithered exposures of the same field. All panels
    show the same $896\times896$ detector pixels on a common
    linear scale. The red circles mark the position of the
    optical afterglow of GRB~241105A as measured with Gemini/GMOS.}
    \label{fig:fors2-fringe}
\end{figure*}

Within each FORS2 dither sequence, the fringes stayed at nearly fixed detector positions but varied in amplitude. To sample the pattern across the detector, we selected 30 pairs of nearby peaks and troughs in each filter. The selection excluded sources, bad pixels, and detector edges. Each pair was measured at the same positions in all exposures. The difference between the median counts in two boxes centered on the peak and trough gave the local fringe contrast. In the $z$ band, for example, we used $5\times5$ pixel boxes. We alternately estimated the typical contrast of each pair and the relative fringe amplitude of each exposure, rejecting outliers at $3\sigma$. The median amplitude was set to unity. After masking sources and subtracting the median sky level, we divided each image by its relative fringe amplitude. The median of the unmasked values at each detector pixel gave the template, which we scaled to each exposure before subtraction. Figure~\ref{fig:fors2-fringe} illustrates the correction for a single $z$-band exposure. Where fringes persisted, we also tested median stacks of images from other FORS2 fields after masking sources and normalizing each image by its sky level.

\section{Empirical Analysis of the Early Afterglow}
\label{app:early}
\label{sec:sed}

The early optical light curve comprises 11 published measurements and 10 Gemini/GMOS and VLT/FORS2 difference measurements spanning 0.41--3.54~days after the burst. We assumed an intrinsic afterglow flux density $F_\nu\propto t^\alpha\nu^\beta$ and negligible SN emission. For the light-curve fit, Galactic and host extinction were approximated by $A_\lambda\propto\lambda^{-1.1}$ and $A_\lambda\propto\lambda^{-1.2}$, respectively. Both the light-curve and spectral fits adopted $A_{V,\rm MW}=0.03$~mag and allowed $A_{V,\rm host}$ to vary.

Following \citet{2025MNRAS.544..548D}, we scaled the VT $B$- and $R$-band flux densities and their uncertainties by factors of 1.19 and 1.09, respectively. For the published photometry, we assumed a host contribution of $1.8\,\mu$Jy in the red bands and zero in VT $B$, with an additional 10\% uncertainty added in quadrature. The fit retained signed flux differences below $3\sigma$ and accounted for correlations arising from shared reference images. For the early afterglow extrapolation, we integrated the model spectrum over each NIRCam passband at both epochs and computed the posterior median of $\Delta F_\nu$ as defined in Appendix~A.

A separate power-law fit to the X-ray light curve assumed a fixed photon index of $\Gamma=2.24$. The XRT counts were treated as Poisson variables and the two FXT fluxes as absorption-corrected measurements with independent Gaussian errors.

As a check on the host extinction, we combined the simultaneous VT $B$ and $R$ measurements at 0.598~days with the XRT and FXT data. The optical-to-X-ray spectrum was modeled as a single power law with $\Gamma=1-\beta$, including Galactic and SMC-like host extinction \citep{1992ApJ...395..130P} and intergalactic absorption \citep{2014MNRAS.442.1805I}. The attenuated spectrum was integrated over the VT passbands \citep{2024RAA....24k5006W} using the original photometry without the above corrections and an $R$-band host contribution of $1.65\,\mu$Jy. A joint fit of the spectral and X-ray temporal indices yields $\beta=-1.10\pm0.06$ and $A_{V,\rm host}=0.19\pm0.09$~mag.

\section{Exact Synchrotron Spectrum with Self-Absorption}
\label{app:sync}
Here we briefly discuss how we efficiently compute the exact synchrotron spectrum for an electron population with a Lorentz factor distribution $n(\gamma)$ moving in an average magnetic field $B$. The electron distribution and magnetic field follow standard afterglow modeling, where we refer the reader to \S \ref{sec:forward_shock} and \citet{2024ApJS..273...17W} for details.

An electron with Lorentz factor $\gamma$ emits synchrotron radiation with a characteristic frequency
\begin{equation}
    \nu_{\rm ch}=\frac{3eB\gamma^2}{4\pi m_e c}.
\end{equation}
The exact synchrotron spectrum emitted by a single electron is \citep{1986rpa..book.....R}
\begin{equation}
    P_{\rm sync}(\nu,\gamma,\theta)=\frac{\sqrt{3}e^3B\sin\theta}{m_e c^2}F\left(\frac{\nu}{\nu_{\rm ch}\sin\theta}\right),
\end{equation}
where $\theta$ is the pitch angle and $F(x)=x\int_x^\infty K_{5/3}(y)\,dy$ is the integral of the modified Bessel function of the second kind. Assuming isotropic magnetic field and electron distributions, we can derive the pitch-angle-averaged spectrum for a single electron,
\begin{equation}
    P_{\rm sync}(\nu,\gamma)=\frac{1}{4\pi}\int P_{\rm sync}(\nu,\gamma,\theta)\,d\Omega=\frac{\sqrt{3}e^3B}{m_e c^2}G(x),
\end{equation}
where $x\equiv \nu/\nu_{\rm ch}$. The function $G(x)$ can be expressed analytically as
\begin{equation}
    G(x) = \frac{x}{20}\left[(8+3x^2)\kappa_{1/3}^2 + 2x\kappa_{1/3}\kappa_{2/3} - 3x^2\kappa_{2/3}^2\right],
\end{equation}
where $\kappa_{1/3}=K_{1/3}(x/2)$ and $\kappa_{2/3}=K_{2/3}(x/2)$.
Here we follow \citet{2010PhRvD..82d3002A} and adopt an analytic approximation to $G(x)$ accurate to $0.2\%$:
\begin{equation}
    G(x)\approx\frac{1.808x^{1/3}}{\sqrt{1+3.4x^{2/3}}}\frac{1+2.21x^{2/3}+0.347x^{4/3}}{1+1.353x^{2/3}+0.217x^{4/3}}e^{-x}.
\end{equation}
The emission coefficient for a population of electrons is then
\begin{equation}
    j_\nu=\frac{1}{4\pi}\int_{\gamma_0}^{\infty}n(\gamma)P_{\rm sync}(\nu,\gamma)\,d\gamma,
\end{equation}
where $\gamma_0=\min(\gamma_m,\gamma_c)$, depending on whether the electrons are in the slow cooling or fast cooling regime.

Similarly, the self-absorption coefficient is given by \citep{1986rpa..book.....R}
\begin{equation}
    \alpha_\nu=-\frac{1}{8\pi m_e\nu^2}\int_{1}^{\infty}\gamma^2P_{\rm sync}(\nu,\gamma)\frac{d}{d\gamma}\left[\frac{n(\gamma)}{\gamma^2}\right]d\gamma.
\end{equation}
Since $n(\gamma)=0$ for $\gamma<\gamma_0$, integrating by parts reduces the above equation to
\begin{equation}
    \alpha_\nu=\frac{\sqrt{3}e^3B}{8\pi m_e^2\nu^2c^2}\int_{\gamma_0}^{\infty}\frac{n(\gamma)}{\gamma^2}\frac{\partial}{\partial\gamma}\left[\gamma^2G(x)\right]d\gamma.
\end{equation}
The derivative can also be evaluated analytically as
\begin{equation}
    \frac{\partial}{\partial\gamma}\left[\gamma^2G(x)\right]=2\gamma H(x),
\end{equation}
where
\begin{equation}
    H(x)=G(x)-xG'(x)=\frac{x}{60}\left[(16 - 9x^2)\kappa_{1/3}^2 + 24x\kappa_{1/3}\kappa_{2/3} + 9x^2\kappa_{2/3}^2\right].
\end{equation}
Similar to $G(x)$, we approximate $H(x)$ with an analytic expression accurate to $0.3\%$:
\begin{equation}
    H(x)\approx 1.2056x^{1/3}\frac{1+1.504x^{2/3}+1.675x^{4/3}}{1+1.292x^{2/3}}e^{-x}.
\end{equation}

We numerically integrate $j_\nu$ and $\alpha_\nu$ using Gauss-Legendre quadrature with an average of four points per order of magnitude. The specific intensity is obtained by solving the radiative transfer equation, which can be approximated by
\begin{equation}
    I_\nu=\frac{j_\nu}{\alpha_\nu}\left(1-e^{-\alpha_\nu\Delta_{\rm fs}}\right),
\end{equation}
where $\Delta_{\rm fs}$ (see \citealt{2024ApJS..273...17W}) is the width of the post-shock fluid shell. Numerical tests show that this emission prescription is only a few times slower than the default model in \texttt{jetsimpy}, while being capable of self-consistently modeling the exact synchrotron spectrum including SSA.

\end{document}